\documentclass[letterpaper]{article}
\usepackage[T1]{fontenc}
\usepackage[utf8]{inputenc}
\usepackage{geometry}
\usepackage{setspace}
\usepackage[articletitle = true]{achemso}
\usepackage{graphicx}
\usepackage{float}
\usepackage{amsmath,amssymb,bm}
\usepackage{xcolor}
\usepackage[colorlinks = true, allcolors = black]{hyperref}
\newif\ifmarkup
\markuptrue

\usepackage{authblk}
\author[1]{Deb Sankar Banerjee}
\author[2]{Xinzhi Li}
\author[2]{Shiladitya Banerjee*}
\affil[1]{Department of Chemical and Biological Sciences \& Department of Physics of Complex Systems, S. N. Bose National Centre for Basic Sciences, Kolkata, India}
\affil[2]{School of Physics, Georgia Institute of Technology, Atlanta, GA 30332, USA}

\title{A growth number controls topological defect states in dense assemblies of semiflexible polymers}
\date{*Email: sbanerjee347@gatech.edu}

\begin{document}

\maketitle

\begin{abstract}
We show that a single dimensionless growth number controls the topological defect states of dense assemblies of growing semiflexible polymers. The growth number compares the bending relaxation time of a polymer with its growth time. Using Langevin dynamics simulations of growing actin filaments without molecular motors, we find that polymerization forces alone sort polar filaments into a nematic phase. Growing ends accumulate at the cores of half-integer defects. Faster growth generates an expansile pressure that buckles filaments. This pressure kinetically traps integer ($+1$) defects, such as spirals and targets, and bound pairs of $+1/2$ defects. The boundaries between defect-poor, half-integer, and integer defect states are lines of constant growth number. Across growth rates and persistence lengths, the number of half-integer defects collapses onto a single curve, with a measured exponent close to the theoretical prediction of $1/3$. Molecular motors lower the barrier for defect nucleation, amplifying the effect of growth.
\end{abstract}

\section{Introduction}

Semiflexible polymers at high density order into nematic phases through excluded-volume interactions~\cite{onsager1949,khokhlov1981,odijk1986}. In a polymer nematic the chains are directed lines, so that director splay requires chain ends and topological defects carry an elastic cost set by chain rigidity~\cite{degennes1977,meyer1982,kamien1992}. These results describe polymers of fixed length at equilibrium. Many polymers instead elongate by monomer addition while already crowded by their neighbors. Actin filaments in living cells are a well-characterized example, with known persistence length, controllable elongation rate, and a structural polarity that directs growth to one end~\cite{pollard2003,blanchoin2014}. How the stresses generated by growth organize such a crowded polymer network is not well understood.

Existing work on actin has instead emphasized self-organization driven by motor activity and crosslinking~\cite{kim2009,murrell2012,linsmeier2016,ennomani2016,popov2016,freedman2017,stam2017,weirich2019,banerjee2020review,wollrab2019}.
In many of these contexts, polarity sorting emerges from filament motility: myosin- or kinesin-based gliding assays and active nematic systems demonstrate that motor-driven sliding and self-propelled motion can align filaments, segregate polarities, and generate nematic order and topological defects~\cite{wollrab2019,weirich2019, sciortino2021, vliegenthart2020filamentous}. In such motility assays, filaments behave as active rods of nearly fixed length whose self-propelled translation, rather than growth, drives large-scale reorganization of the polarity field. Crucially, the defects generated in standard motor-driven active nematics are predominantly $+1/2$ and $-1/2$ singularities that are highly motile, continually created and annihilated, and associated with persistent active flows~\cite{sanchez2012spontaneous, shankar2022topological}.  While specific motor-driven crosslinking and sliding interactions can stabilize integer ($+1$) defects such as asters, vortices, and rotating spirals~\cite{kruse2004,surrey2001}, such higher-order topologies remain energetically costly in active nematics and have not been observed in unconfined systems without motors. Furthermore, while recent work demonstrates that topological defects in crosslinked active solids concentrate motor-driven contractile stresses to induce material fracture~\cite{chen2026}, the stabilizing role of expansile growth remains unexplored.

In contrast, the role of filament growth itself as a driver of large-scale organization has received comparatively little attention. Recent \textit{in vitro} experiments have shown that polymerization dynamics can promote polarity sorting, as barbed ends of filaments grow toward each other and coalesce, generating aligned structures and nematic order even in the absence of motors~\cite{koster2016, e2011}. Unlike motility-driven systems, governed by the translation of fixed-length rods, growth-driven systems continuously inject new contour length into a locally crowded environment. This acts as an internal, expansile ``growth pressure'' that forces filaments to buckle and cooperate. Topological defects are increasingly recognized as key organizing centers for active and living matter~\cite{maroudas2021, ravichandran2025topology, copenhagen2021}. Yet, despite recent observations of correlated bending and kinetically trapped nematic defects in growing networks~\cite{banerjee2024growth}, the interplay between filament polymerization, steric confinement, and defect organization remains largely unexplored.

\begin{figure}[htb!]
\includegraphics[width=\linewidth]{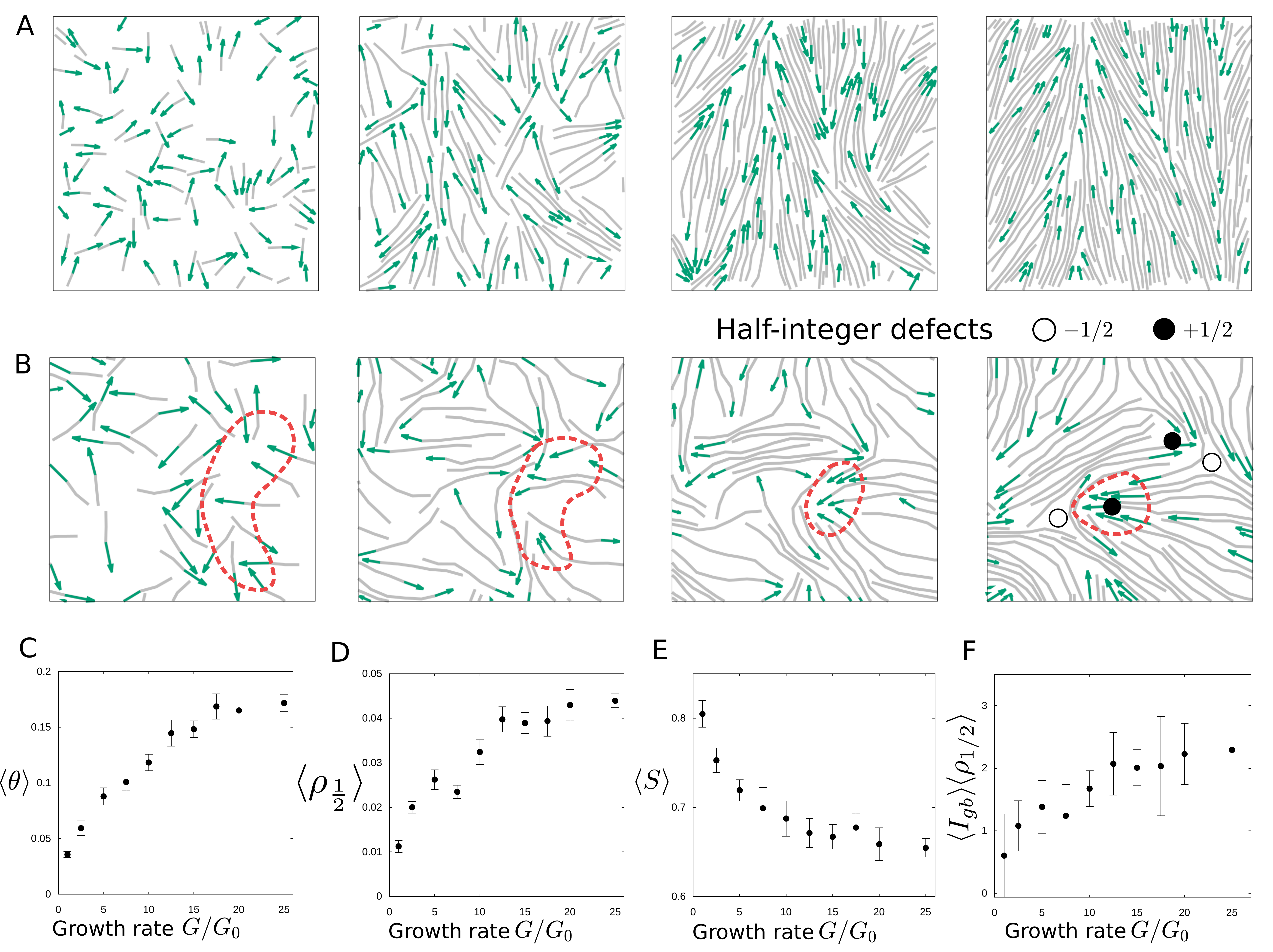}
\caption{{\bf Growth-induced polarity sorting drives half-integer defect nucleation.} (A) Time-lapse snapshots of a growing filament network demonstrating the spontaneous emergence of a defect-free nematic phase. For stiff filaments, steric collisions between elongating filaments drive smooth orientational alignment. Throughout all snapshots, filament barbed ends are indicated by green arrows. (B) For more flexible filaments at the same growth rate, strong expansile ``growth pressure'' forces filaments to buckle, driving localized polarity sorting and the nucleation of half-integer topological defects. Growing barbed ends (green arrows) actively accumulate and jam at $+1/2$ defect cores (highlighted by red dashed loops). Black and white circles denote $+1/2$ and $-1/2$ defects, respectively. (C) Mean filament compressive strain, $\langle\theta\rangle$, increases monotonically with growth rate. (D, E) Faster growth elevates the density of half-integer defects $\langle\rho_{1/2}\rangle$ (D) and correspondingly reduces the average macroscopic nematic order $\langle S \rangle$ (E). (F) The composite polarity-sorting metric, $\mathcal{P}$, increases with growth rate, reflecting the simultaneous proliferation of defects and the enhanced accumulation of barbed ends at their cores. The growth rate is $G/G_0=1$, for both panels A $\&$ B. Here $G_0$ is the bare actin barbed end growth rate, given by $G_0=11.4\,\mu\mathrm{M}^{-1}\,\mathrm{s}^{-1}$. The persistence length is $L_p=60\,\mu \text{m}$ and $L_p=17\,\mu \text{m}$ for panels A $\&$ B, and $L_p=17\,\mu$m for panels C--F, where the growth rate is varied. Error bars denote the standard error of the mean (sem). The actin density is $15\,\mu$M and filament length $L=10\,\mu$m for all results. }
\label{fig:half_integer}
\end{figure}  

Here, we develop a minimal agent-based model to systematically disentangle polarity sorting arising from growth-generated stresses from that driven by motor-induced motility. We show that rapid filament growth under self-confinement acts as a one-way topological ratchet. Polymerization-driven forces alone are sufficient to drive the spatial sorting of polar filaments into an emergent active nematic phase, leading to the kinetic trapping of highly curved filament assemblies. We find that this growth-induced pressure can overcome standard elastic penalties, stabilizing not only half-integer defects but also long-lived integer ($+1$) topologies, such as spirals and targets, without the need for external confinement. While the bulk network exhibits nematic symmetry due to steric alignment, the microscopic polarity of the growing filaments is preserved and actively sequestered at the defect cores, where barbed ends continually accumulate. We show that the transitions between defect states are controlled by a single dimensionless growth number, which collapses the defect number measured across growth rates and persistence lengths. Finally, we demonstrate that adding active motors to growing networks lowers the energetic barrier for defect nucleation.

\section{Results}
To investigate the role of continuous polymerization in shaping active filament networks, we simulated the self-assembly of two-dimensional actin networks using AFINES, an agent-based modeling framework that we previously developed~\cite{freedman2017,freedman2018nonequilibrium} and applied to growing filament networks~\cite{banerjee2024growth} (details in Methods). Briefly, we initialized a simulation domain with a fixed density of actin nucleators and a finite, limiting pool of G-actin monomers~\cite{banerjee2022bpj}. Filaments are modeled as semi-flexible, polar worm-like chains that undergo directed elongation exclusively at their barbed ends. Filaments are not crosslinked and interact via steric volume exclusion, meaning they cannot physically cross one another. By initiating growth without the presence of molecular motors, this setup allows us to strictly isolate the mechanical consequences of {\it growth pressure}, which is the expansile stress generated by the continuous injection of new contour length into a crowded environment. As the simulations progress, individual filaments polymerize, rapidly increasing the local packing fraction. Once the filaments reach lengths comparable to the average inter-filament distance, steric confinement forces neighboring filaments to align their primary axes to minimize excluded volume penalties (Fig.~\ref{fig:half_integer}A). This collision-induced alignment spontaneously drives the initially isotropic network into an emergent macroscopic nematic phase. For rigid filaments of length $\ell$ at number density $\rho_{num}$, Onsager theory in two dimensions places the isotropic to nematic transition at $\rho_{num}\ell^2=3\pi/2$~\cite{kayser1978}. Filaments growing at fixed $\rho_{num}$ therefore order once they exceed $\ell^*=(3\pi/2\rho_{num})^{1/2}$. In our simulations $\rho_{num}L^2\approx 25$, where $L$ is the final filament length, well above this threshold.

\subsection{Polymerization pressure drives polarity sorting and half-integer defect nucleation}

Because the injection of new contour length is strictly directional, growing barbed ends continuously push against their locally crowded environment. We find that this targeted ``growth pressure'' causes the filaments to buckle and cooperatively bend, generating local stress gradients. To resolve these internal stresses, the network undergoes spatial polarity sorting, forcing the accumulating barbed ends into localized orientational singularities. Consequently, these growth-induced stresses give rise to characteristic nematic textures with $+1/2$ and $-1/2$ defects (Fig.~\ref{fig:half_integer}B \& Supplementary Movie~S1). Barbed ends accumulate at the $+1/2$ defect cores, indicating that polarity sorting is concentrated near defect centers. 

Varying the growth rate $G$ at a fixed filament density and persistence length, we find that the mean compressive strain per filament $\langle \theta\rangle$ increases monotonically with growth rate (Fig.~\ref{fig:half_integer}C). The average density of half-integer defects ($\langle\rho_{1/2}\rangle$) increases with increasing growth rate (Fig.~\ref{fig:half_integer}D) and consequently the average nematic order ($\langle S\rangle$) decreases (Fig.~\ref{fig:half_integer}E). This demonstrates that faster growth promotes local curvature and defect nucleation at the expense of large-scale orientational order.

The accumulation of barbed ends at $+1/2$ cores follows from a geometric constraint on filament ends. Let $\mathbf{m}(\mathbf{r})$ denote the local polarity, defined as the average unit tangent of the filaments directed from the pointed end to the barbed end, and let $\rho(\mathbf{r})$ be the filament length density. Each filament is a directed line that starts at its pointed end and terminates at its barbed end, so the polar flux $\rho\mathbf{m}$ obeys
\begin{equation}
\nabla\cdot(\rho\,\mathbf{m})=n_--n_+ \;,
\label{eq:ends}
\end{equation}
where $n_+$ and $n_-$ are the number densities of barbed and pointed ends. This is the two-dimensional, polar form of the relation between splay and chain ends in polymer nematics~\cite{degennes1977,meyer1982,kamien1992}. Consider a disc of radius $b$ centered on a $+1/2$ defect, whose director is $\mathbf{n}=(\cos(\varphi/2),\sin(\varphi/2))$ at polar angle $\varphi$. If filaments on all sides point toward the core with polar order $m=|\mathbf{m}|$, integrating Eq.~(\ref{eq:ends}) over the disc gives the excess of barbed over pointed ends inside it,
\begin{equation}
\Delta N=\rho m b\int_0^{2\pi}\left|\cos\frac{\varphi}{2}\right|d\varphi=4\rho m b \;.
\label{eq:endexcess}
\end{equation}
A polarity-sorted $+1/2$ defect must therefore contain an excess of barbed ends that increases with the degree of sorting, whereas a core of mixed polarity ($m=0$) requires none. The clustering of barbed ends at defect cores is thus a direct measure of polarity sorting.


To quantify polarity sorting, we thus utilize a barbed-end clustering measure, $I_{gb}$, based on the excess radial distribution of barbed ends relative to filament beads~\cite{freedman2018nonequilibrium} (see Methods Section for details). We then define a composite metric
$\mathcal{P}=\langle I_{gb}\rangle \langle \rho_{1/2}\rangle$, which weights polarity sorting by defect abundance. $\mathcal{P}$ increases with growth rate (Fig.~\ref{fig:half_integer}F), reflecting that faster growth not only produces more defects but also concentrates barbed ends more strongly at defect cores.

Conceptually, these growth-driven effects fundamentally differ from polarity sorting in motility assays, where motors translate or slide filaments of fixed length and alignment arises from active collisions~\cite{sciortino2021}. Here, alignment and defect formation instead emerge from the injection of new length under self-confinement. Barbed-end polymerization generates internal expansile stresses that force filaments to bend and rearrange, sequestering the resulting polarity sorting directly around the nucleated nematic defects.

\subsection{Growth pressure stabilizes long-lived integer defects and bound defect pairs}

\begin{figure}[htb!]
   \includegraphics[width=\linewidth]{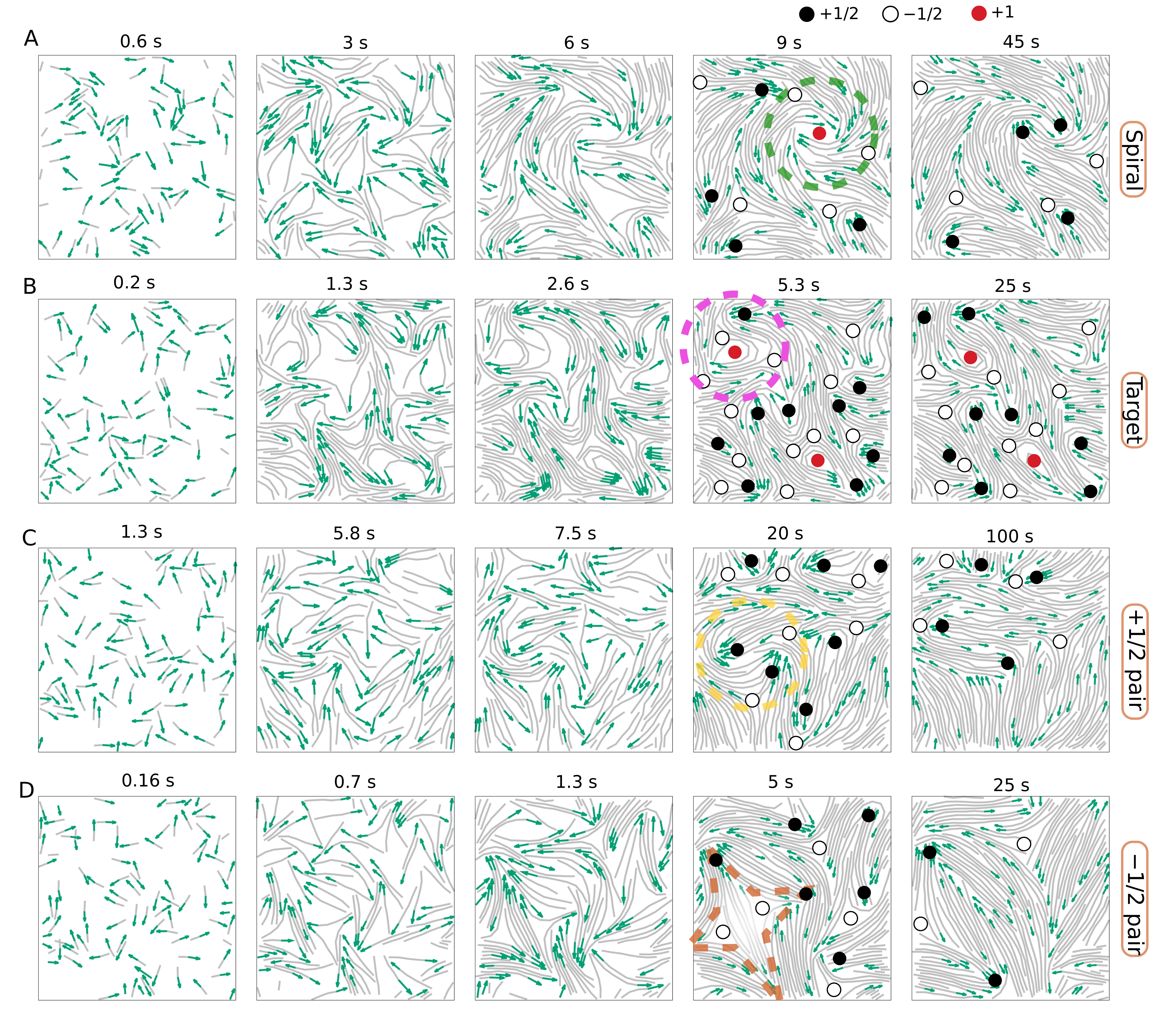}
    \caption{{\bf Growth stabilizes integer defects and bound half-integer pairs.} Time-lapse snapshots of growing filament networks, with barbed ends indicated by green arrows and defect cores marked (filled black: $+1/2$; open: $-1/2$; red: $+1$, identified as described in Methods). (A) Formation of a $+1$ spiral (tilted vortex), where filament orientations wind azimuthally around the core. (B) Formation of a $+1$ target defect characterized by concentric orientational rings. (C) Fragmentation of an incipient $+1$ core into a bound $+1/2$ pair. (D) Formation of a $-1/2$ defect pair, which localizes in a lower-density region. In rows A to C, the final frame (45 s, 25 s and 100 s) shows the defect structure long after nucleation: the spiral in (A) has fragmented into a bound $+1/2$ pair, while the target (+1 defect) cores in (B) and the bound $+1/2$ pair in (C) persist over timescales far exceeding their formation time. This long-time persistence is the signature of kinetic trapping by growth pressure. Row D shows that negative topological charge appears only as $-1/2$ defects; no $-1$ defect forms. For panels A--C, the persistence length is $L_p=17\ \mu \text{m}$ and the growth rates are $G/G_0=5, 20, 2.5$. For panel D, the persistence length and growth rate are $L_p=75\ \mu \text{m}$ and $G/G_0=20$. Here $G_0=11.4\,\mu\mathrm{M}^{-1}\,\mathrm{s}^{-1}$. The actin density is $15\,\mu$M and $L=10\ \mu$m for all results shown here.}
\label{fig:integer_example}
\end{figure}

While half-integer defects are a hallmark of active nematics~\cite{giomi2013,doostmohammadi2018active,shankar2022topological}, classical continuum theory dictates that integer ($+1$) defects are energetically prohibitive, typically relaxing and separating into pairs of $+1/2$ defects due to high elastic bending penalties~\cite{chaikin1995}. We find that beyond a critical growth rate threshold, the localized injection of monomers overcomes these elastic barriers (Fig.~\ref{fig:integer_example}). We observe the nucleation and kinetic trapping of $+1$ integer defects (Fig.~\ref{fig:integer_example}A, B \& Supplementary Movies~S2 and S3).

These integer defects predominantly adopt two distinct, highly curved morphologies: spiral (vortex-like) defects, where filament orientations wind azimuthally around a central core (Fig.~\ref{fig:integer_example}A), and target-like defects characterized by tight, concentric orientational rings (Fig.~\ref{fig:integer_example}B). The emergence of these specific structures is a direct manifestation of growth pressure acting as a topological ratchet. Because the growing barbed ends are sterically trapped in a dense environment, they continuously buckle inward, forcing the nematic field into these tightly wound $+1$ configurations rather than allowing the network to smoothly reorient and dissipate the stress.

We observe that these integer defects exist in a delicate balance between active confinement and elastic repulsion, and are sometimes transient. When the local bending penalty momentarily exceeds the confining growth pressure, a $+1$ spiral can fragment into a pair of $+1/2$ defects. Yet, unlike in motor-driven systems where such defects would rapidly propel away from one another~\cite{doostmohammadi2018active}, the surrounding crowded, polymerizing network acts as an active cage. The fragmented $+1/2$ defects separate only slowly over the duration of the simulation (Fig.~\ref{fig:integer_example}A, Supplementary Movie~S2). In many runs, an incipient spiral forms but rapidly resolves into this bound $+1/2$ pair before a distinct $+1$ core can fully stabilize (Fig.~\ref{fig:integer_example}C \& Supplementary Movie~S4).

This kinetic trapping can be understood through a simple mechanical energy balance. We develop this balance using continuum nematic elasticity, which provides an approximate scaling framework for the state boundaries and defect energetics. We note that the strict scale separation assumed by Frank elasticity is marginal in our system, where filament lengths are comparable to the simulation box, and the predictions should be understood as order-of-magnitude estimates rather than quantitative fits.

\begin{figure}
   \includegraphics[width=\linewidth]{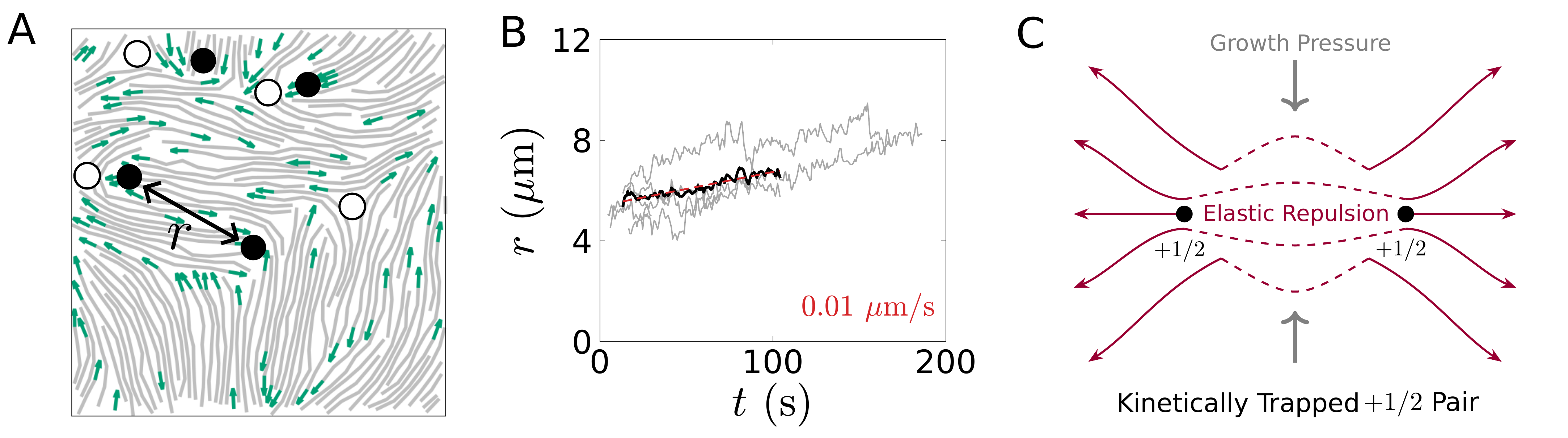}
    \caption{{\bf Growth pressure traps bound $+1/2$ defect pairs.} (A) Snapshot of a bound pair of $+1/2$ defects formed by fragmentation of an incipient spiral, with separation $r$. Filled and open circles mark $+1/2$ and $-1/2$ defects. (B) Mean pair separation $r(t)$. Gray: means over the pairs at each of five growth rates, $G/G_0=2.5$--$12.5$ (4 to 10 pairs each). Black: mean over all 34 pairs while at least 26 are tracked. Dashed: linear fit, $0.01\,\mu$m/s. (C) Schematic of the force balance: elastic repulsion between the like-signed cores is opposed by the growth pressure of the surrounding network, giving a finite separation $r_{eq}$. Parameters: $L_p=17\,\mu$m, actin density $15\,\mu$M, $L=10\,\mu$m.}
\label{fig:plushalf_pair}
\end{figure}

In standard Frank elasticity, two $+1/2$ defects fractionating from a $+1$ core repel each other to minimize bending energy, yielding an elastic potential that decreases logarithmically with separation distance $r$:
\begin{equation}
U_{el}(r) \approx -\frac{\pi K}{2} \ln\left(\frac{r}{r_c}\right)
\label{eq:U_el}
\end{equation}
where $K$ is the nematic elastic constant, $r_c$ the defect core radius, and the prefactor follows from the interaction $-2\pi K s_1 s_2\ln(r/r_c)$ for $s_1=s_2=1/2$. However, in our growing network, separating the defects requires displacing the surrounding matrix and pushing against the active pressure generated by the surrounding jammed network, which resists the inflation of any low-order region embedded within it. The active pressure is given by $\sigma_{act} =\frac{1}{2} \rho \zeta v_g L$, where $\zeta$ is the friction coefficient, $v_g$ the growth velocity, $L$ the filament length, and $\rho$ the filament length density (Appendix). The growth velocity is set by the controlled growth rate $G$ through $v_g = G c\,\delta$, where $c$ is the free G-actin concentration and $\delta$ is the contour length added per subunit (Methods). The mechanical work required to expand the defect core area against this growth pressure creates a steep confining potential, $U_{conf}(r) \approx \alpha \sigma_{act} r^2$, where $\alpha$ is an $\mathcal{O}(1)$
geometric constant reflecting the two-dimensional scaling of the disturbed core area with separation, $\Delta A \sim r^2$. The total effective potential experienced by the defect pair is therefore a confining well:
\begin{equation}
U_{total}(r) \approx -\frac{\pi K}{2} \ln\left(\frac{r}{r_c}\right) + \frac{1}{2}\alpha \rho \zeta v_g L r^2
\label{eq:U_total}
\end{equation}
Minimizing this potential ($\partial U / \partial r = 0$) reveals that the active cage halts the elastic repulsion at a stable, finite equilibrium distance:
\begin{equation}
r_{eq} \approx \sqrt{\frac{\pi K}{2\alpha \rho \zeta v_g L}}
\label{eq:req}
\end{equation}
This force balance can account for the long-lived $+1/2$ pairs observed in our simulations. The balance holds while filaments elongate. Once the monomer pool is depleted and growth ceases, the pair remains trapped by the jammed network. At the resolution of our defect detection (grid spacing $1.33\,\mu$m, Methods), a pair with separation below one grid spacing is not distinguishable from a $+1$ core.

To quantify this trapping, we tracked the separation $r(t)$ between the two $+1/2$ cores formed when an incipient spiral fragments (Fig.~\ref{fig:plushalf_pair}A, Methods). Averaged over 34 pairs, the mean separation increases slowly, at about $0.01\,\mu$m/s (Fig.~\ref{fig:plushalf_pair}B), two orders of magnitude below the motor speed (Table~\ref{tab:parameters}). The two cores neither annihilate nor escape. Two like-signed $+1/2$ defects in an unconfined nematic repel logarithmically and separate until they meet defects of opposite charge. This slow separation is consistent with the trapping described above (Fig.~\ref{fig:plushalf_pair}C).

We do not observe the formation of stable $-1$ integer defects. The geometry of a $-1$ singularity requires filaments to splay outward and intersect at sharp angles, a configuration heavily penalized by the strict steric volume exclusion in our growing model. Instead, the network accommodates negative topological charge strictly through individual $-1/2$ defects or diffuse $-1/2$ defect pairs (Fig.~\ref{fig:integer_example}D \& Supplementary Movie~S5), which tend to localize in regions of lower filament density where the nematic field is less influenced by growth pressure.

The observed asymmetry between positive and negative topological charges is a direct consequence of the extensile character of barbed-end polymerization. A growing filament pushes outward from its tip, generating an expansile force dipole (Appendix) analogous to the extensile active stress in motor-driven nematics. Extensile active nematics are unstable to bend deformations, preferentially amplifying curl-rich director configurations~\cite{shankar2022topological}. The $+1$ spirals and targets nucleated in our simulations are precisely these bend-rich topologies. A $-1$ singularity, by contrast, requires a splay-rich director configuration that the extensile instability suppresses and steric exclusion additionally penalizes. The charge asymmetry is therefore a geometric signature of the extensile nature of polymerization: the same directional growth that generates confinement pressure selectively nucleates bend-rich $+1$ topologies and excludes splay-rich $-1$ configurations.

\subsection{The state diagram is organized by a single dimensionless parameter}

\begin{figure}[htb!]
   \includegraphics[width=\linewidth]{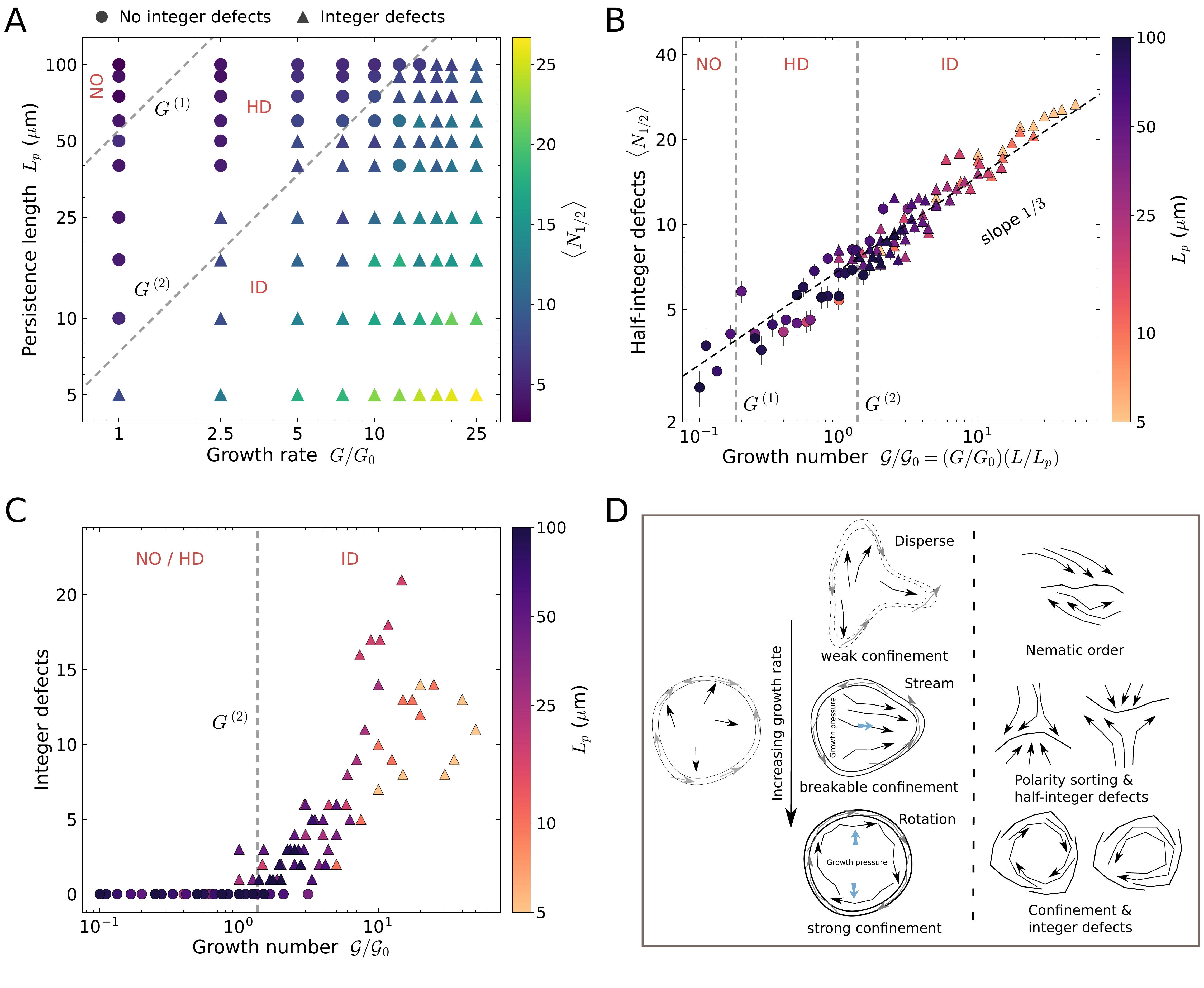}
    \caption{{\bf Integer defect formation is controlled by growth rate and persistence length.} (A) A state diagram in filament growth rate and persistence length, on logarithmic axes, showing regions with integer (and half-integer) defects (ID), only half-integer defects (HD) and nematic order with few defects (NO). Triangles: at least one integer defect or bound $+1/2$ pair detected; circles: none. Here $G_0$ is the bare actin barbed end growth rate, given by $G_0=11.4\,\mu\mathrm{M}^{-1}\,\mathrm{s}^{-1}$. Color indicates the average number of half-integer defects, $\langle N_{1/2}\rangle$. Dashed lines show the linear scaling of Eqs.~(\ref{eq:G1}) and (\ref{eq:G2}), which are lines of constant $G/L_p$ and have unit slope on these axes. (B) $\langle N_{1/2}\rangle$ for the points in (A) plotted against the growth number, $\mathcal{G}/\mathcal{G}_0=(G/G_0)(L/L_p)$. Color indicates $L_p$; circles and triangles as in (A). Error bars denote the standard error of the mean. Black dashed line: slope $1/3$ [Eq.~(\ref{eq:onethird})]. Gray dashed lines: the two boundaries of (A). (C) Number of integer defects (spirals, bound $+1/2$ pairs and loops) for all 100 conditions against $\mathcal{G}/\mathcal{G}_0$. Color indicates $L_p$. Dashed line: the HD to ID boundary of (A). (D) Schematic explaining how filaments co-operate to give rise to the emergent defect morphology. The actin density is $15\,\mu$M for all results shown here.}
\label{fig:defect_phasedia}
\end{figure}

The emergence of integer defects and the extent of correlated bending depend heavily on the interplay between growth rate and filament bending rigidity. To dissect this relationship, we construct a state diagram in the plane of growth rate ($G$) and persistence length ($L_p$) at a fixed actin density (Fig.~\ref{fig:defect_phasedia}A), where $L/L_p$ ranges from $0.1$ to $2$. We identify three distinct morphological regimes: Nematic Order (NO), Half-Integer Defects (HD), and Integer Defects (ID). The transitions between these regimes are governed by a competition between active growth-induced stress and the network's capacity for elastic relaxation under varying degrees of steric confinement (Fig.~\ref{fig:defect_phasedia}D). We show below that both transitions are controlled by a single dimensionless growth number.

At low growth rates, steric confinement is weak. Filaments can continuously slide and reorient as they grow, dissipating stresses smoothly to maintain high nematic order (the NO regime) with few topological defects. However, as the growth rate increases, this confinement strengthens. The longitudinal compressive stress generated by a filament elongating at velocity $v_g$ against the local frictional drag ($\zeta$) of the network eventually overcomes the filament's bending rigidity ($\kappa = k_B T L_p$). This first state boundary, separating the NO and HD regimes, is driven by this fundamental buckling instability. When the active growth force $F_{act} \approx \zeta v_g L$ exceeds the Euler buckling threshold $F_{buckle} = \pi^2 k_B T L_p / L^2$, the filament buckles, nucleating $+1/2$ and $-1/2$ defects. Equating these forces yields an approximately linear state boundary (Fig.~\ref{fig:defect_phasedia}A):
\begin{equation}
G^{(1)} \approx \left(\frac{\pi^2 k_B T}{c_0\delta\zeta L^3}\right) L_p \;,
\label{eq:G1}
\end{equation}
where we used the relation $v_g=Gc_0\delta$, with $c_0$ the initial G-actin concentration and $\delta$ the contour length added per subunit.

This criterion defines a characteristic length. A filament of length $\ell$ growing at velocity $v_g$ buckles once the load $\zeta v_g\ell$ exceeds $\pi^2\kappa/\ell^2$, that is, once it outgrows the growth-buckling length $L_c=(\pi^2\kappa/\zeta v_g)^{1/3}$. Comparing $L_c$ with the final filament length $L$ defines the growth number
\begin{equation}
\mathcal{G}=\frac{\zeta v_gL^3}{\kappa}=\pi^2\left(\frac{L}{L_c}\right)^3=\frac{\zeta c_0\delta L^3}{k_BT}\,\frac{G}{L_p}\;,
\label{eq:growthnumber}
\end{equation}
which is the ratio of the bending relaxation time of a filament, $\zeta L^4/\kappa$, to its growth time, $L/v_g$. Eq.~(\ref{eq:G1}) is the line $\mathcal{G}=\pi^2$. We note that the growth number has the same form as the flexure number $f_pL^3/\kappa$ of self-propelled semiflexible filaments~\cite{iseleholder2015}, with the propulsion force per unit length $f_p$ replaced by the drag $\zeta v_g$ on an elongating filament.

At even higher growth rates (``strong confinement'', Fig.~\ref{fig:defect_phasedia}D), the system enters the ID regime. Here, the growth pressure is large enough to reorganize entire filament bundles: confining ``cavities'' formed by neighboring filaments lead to large-scale rotational rearrangements that produce highly curved, kinetically trapped integer $+1$ defects (spirals or targets) and bound defect pairs. In  nematics, a $+1$ defect is energetically unstable and will spontaneously fractionate into two $+1/2$ defects. The free energy penalty resisting the stabilization of a $+1$ core relative to a $+1/2$ pair is given by standard Frank elasticity:
\begin{equation}
\Delta \mathcal{F}_{el} = \frac{\pi K}{2} \ln\left(\frac{R}{r_c}\right) + E_{core}
\end{equation}
where $K$ is the emergent nematic elastic constant ($K \propto k_B T L_p\rho$), $R$ is the system size, $r_c$ is the defect core radius, and $E_{core}$ is the finite energy penalty associated with the highly deformed core regions.

For the $+1$ integer defect to be stabilized, the active network must perform sufficient mechanical work to continuously confine the repelling $+1/2$ singularities within a single core of area $\sim r_c^2$. The continuous injection of monomers generates a macroscopic active stress, $\sigma_{act} \approx \frac{1}{2}\rho \zeta v_g L$. The work done by this growth pressure to compress the defect is therefore $W_{act} \approx \sigma_{act} r_c^2 \approx \frac{1}{2}\rho \zeta v_g L r_c^2$. Equating the active work to the elastic penalty sets the growth-rate threshold for integer defects:
\begin{equation}
G^{(2)} \approx \frac{2}{c_0\rho\delta \zeta L r_c^2} \left[ \frac{\pi k_B T L_p\rho}{2} \ln\left(\frac{R}{r_c}\right) + E_{core} \right]\;.
\label{eq:G2}
\end{equation}

Within the tightly wound core of a $+1$ spiral or target, the continuum approximation breaks down and the energy is dominated by the bare bending cost of individual filaments, $E_{core} \propto \kappa / r_c \propto k_B T L_p / r_c$. With $K\propto k_BTL_p\rho$, both terms in Eq.~(\ref{eq:G2}) scale linearly with $L_p$, and $\rho$ cancels from the elastic term. 
The HD to ID boundary is therefore also linear in $L_p$, at higher growth rates than $G^{(1)}$, consistent with Fig.~\ref{fig:defect_phasedia}A. Equivalently, Eq.~(\ref{eq:G2}) is a line of constant growth number, at a value larger than $\pi^2$. This indicates that growth pressure must overcome both long-range nematic elasticity and bending penalties to stabilize integer topological defects.

The growth number can be written as $\mathcal{G}=\mathcal{G}_0\,(G/G_0)(L/L_p)$, with $\mathcal{G}_0=\zeta c_0\delta G_0L^2/k_BT$. Taking $\zeta$ equal to the viscous drag per unit length of an isolated filament, $\zeta_0\approx0.009$\,pN\,s/$\mu$m$^2$ (Methods), gives $\mathcal{G}_0\approx110$. The growth number is the product of the growth rate and the filament flexibility $L/L_p$, which we vary from $0.1$ to $2$. At fixed $L$, the state of the network should therefore depend on $G$ and $L_p$ only through the ratio $G/L_p$. Moreover, a growing filament buckles each time its straight leading segment outgrows $L_c$, so that a filament of final length $L$ acquires of order $L/L_c$ bends. If half-integer defects nucleate at these bends, their average number $\langle N_{1/2}\rangle$ scales as
\begin{equation}
\langle N_{1/2}\rangle\propto\frac{L}{L_c}\propto\mathcal{G}^{1/3}\propto\left(\frac{G}{L_p}\right)^{1/3}.
\label{eq:onethird}
\end{equation}
Both predictions agree with the simulations. The average number of half-integer defects for the 100 combinations of $G$ and $L_p$ in Fig.~\ref{fig:defect_phasedia}A collapses onto a single curve when plotted against $\mathcal{G}/\mathcal{G}_0$ (Fig.~\ref{fig:defect_phasedia}B). The ratio $G/L_p$ accounts for $94\%$ of the variance of $\ln\langle N_{1/2}\rangle$, compared with $46\%$ for $G$ alone and $48\%$ for $L_p$ alone, and a fit with independent exponents gives $\langle N_{1/2}\rangle\propto G^{0.36}L_p^{-0.37}$. A power-law fit in $G/L_p$ gives an exponent of $0.36\pm0.02$, close to the predicted $1/3$. 

The same ratio controls the integer defects (Fig.~\ref{fig:defect_phasedia}C). No integer defect forms in any condition with $\mathcal{G}/\mathcal{G}_0<1$, and their number increases above this value, with a rank correlation of $0.92$ with $G/L_p$ compared with $0.59$ with $G$ alone. A single value, $\mathcal{G}/\mathcal{G}_0\approx1.4$, separates networks with and without integer defects to within 7 of the 100 points. For the most flexible filaments ($L/L_p=2$) the number of integer defects is lower than for $L/L_p=1$ and $0.6$ at comparable $G/L_p$.

\begin{figure}[t]
\includegraphics[width=\linewidth]{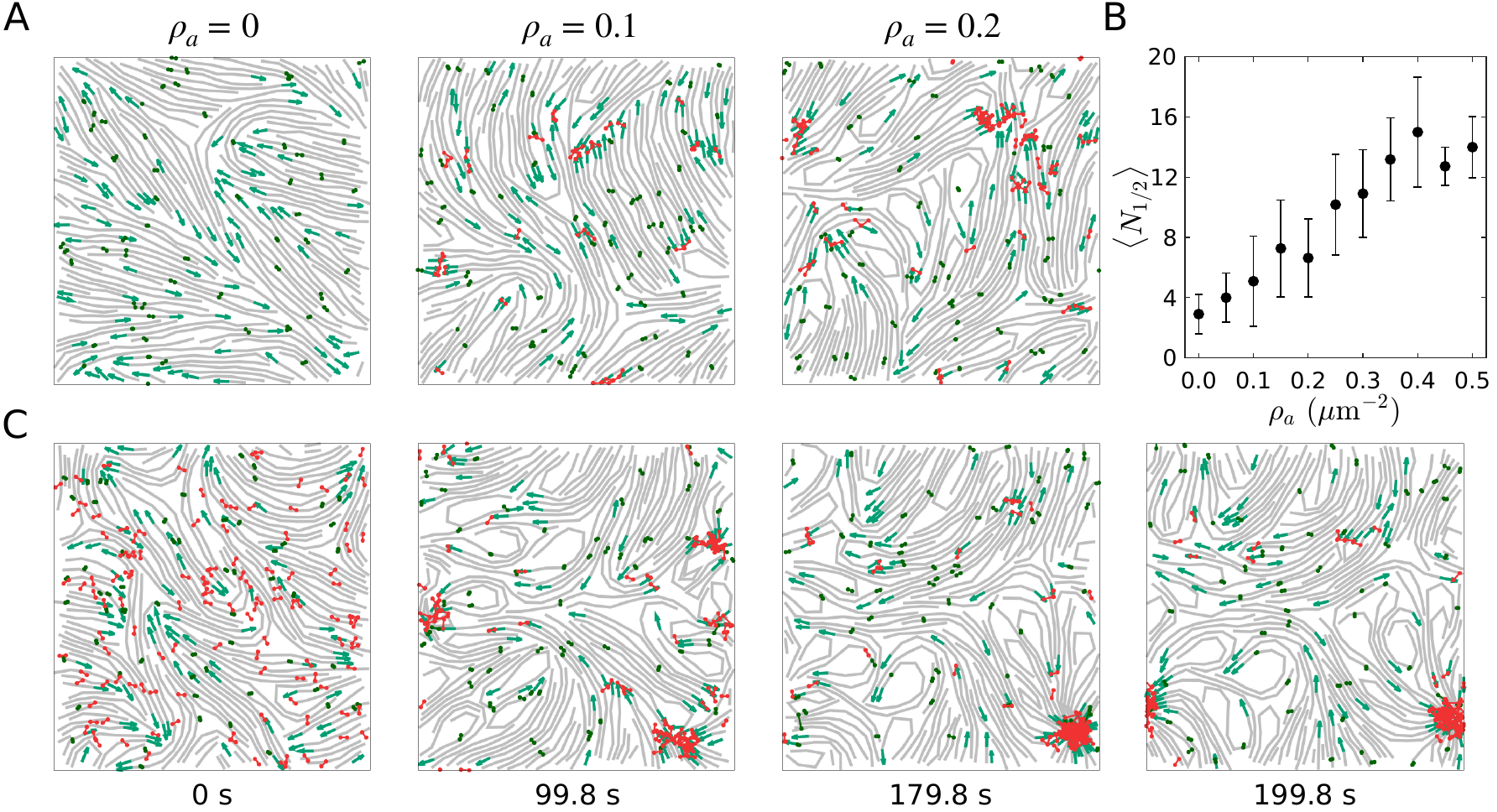}
\caption{{\bf Active motors promote the formation of half-integer defects.}
(A) Final steady-state configurations of growing actin filament networks at increasing active motor densities $\rho_a = 0$ (left), $0.1$ (middle), and $0.2$ $\mu$m$^{-2}$ (right).
(B) Mean number of half-integer defects, $\langle N_{1/2}\rangle$, versus motor density $\rho_a$. The growth rate is fixed at a low value, $G/G_0=1$, to isolate the effect of motor activity from growth. The integration time step with motors is $\Delta t = 10^{-5}$\,s. Error bars represent $\pm$1 standard deviation.
(C) Time-lapse snapshots showing the evolution of a filament network of fixed size following the introduction of active motors ($\rho_a = 0.3$ $\mu$m$^{-2}$).
}
\label{fig:motors}
\end{figure}

\subsection{Motor activity lowers the barrier for defect nucleation}
In physiological contexts, the structure of the actin cytoskeleton is sculpted simultaneously by polymerization and motor-driven contractile stresses. Having established that rapid growth alone acts as a topological ratchet to stabilize defects, we next examine how motor activity influences this growth-driven organization. To capture this interplay, we introduce myosin-like molecular motors into our simulations. In the AFINES framework, motors are represented as compliant, two-headed Hookean springs~\cite{freedman2017}. Once bound to neighboring filaments, these motor heads walk toward the barbed ends with a load-dependent velocity, stalling under high tension. This directed stepping slides filaments past one another, generating active contractile and shearing stresses within the network.

To isolate the contribution of motor activity from growth-induced stresses, we fix the filament growth rate at a low value ($G/G_0=1$), in a regime where growth pressure alone produces a relatively sparse distribution of defects, and vary the active motor density. As shown in Fig.~\ref{fig:motors}A, increasing the motor density yields progressively more distorted polarity fields. Quantitatively, the number of half-integer defects increases overall with the concentration of active motors (Fig.~\ref{fig:motors}B). Time-resolved snapshots further illustrate that the introduction of active motors drives polarity rearrangements within the growing network, actively fracturing the nematic domains (Fig.~\ref{fig:motors}C), with motors aggregating into dense clusters at late times.

Mechanistically, this suggests that motor-driven sliding effectively lowers the energetic barrier for the buckling instability described in the previous section. While growth generates strictly longitudinal compressive stress by injecting new material into confined spaces, molecular motors generate local shear and contractile forces along the filament polarity. These motor-induced stresses compound the growth-generated pressure, creating local distortions in the polarity field. Consequently, the filaments buckle and nucleate $+1/2$ and $-1/2$ defects at growth rates that would otherwise produce few defects. These results highlight how active motor forces amplify topological disorder, nucleating defects at a growth rate where growth alone produces few.

\section{Discussion}
In this study, we demonstrate that the localized growth pressure generated by barbed-end polymerization of actin filaments is sufficient to drive polarity sorting and the nucleation of nematic defects, even in the complete absence of molecular motors. Unlike standard active nematics, which typically exhibit chaotic, fluid-like flows where defects continuously self-propel and annihilate~\cite{shankar2022topological, doostmohammadi2018active}, growth in a sterically crowded environment acts as a topological ratchet. Rapid polymerization forces filaments to cooperatively buckle, trapping them in highly curved configurations. This kinetic trapping overcomes elastic energy penalties to stabilize integer ($+1$) defects and bound $+1/2$ pairs. Because this kinetic trapping yields a jammed, solid-like network rather than a dynamic active fluid, it provides a mechanism by which cells can build stable, force-transmitting architectures and encode topological defects into their networks. This expansile stabilization stands in contrast to motor-driven active solids, where defects instead concentrate contractile stresses to drive spontaneous material fracture and tearing~\cite{chen2026}.

The emergence of these defect-rich states is governed by a competition between the active injection of filament length and the network's capacity for elastic relaxation. By tuning the filament bending rigidity, growth rate, and the presence of motor-induced contractile stresses, the network can be driven across distinct morphological state boundaries. In biological contexts, cells could actively manipulate these exact parameters: regulating localized G-actin pools, altering effective stiffness via actin-binding proteins, or modulating myosin activity, in order to steer the local cytoskeleton into specific topological regimes.

The growth number $\mathcal{G}=\zeta v_gL^3/\kappa$ that quantifies this competition is not specific to actin. It applies to any semiflexible polymer that elongates against friction from its surroundings. For self-propelled filaments of fixed length, a large flexure number winds single filaments into spirals that rotate~\cite{iseleholder2015}. Here the filaments do not translate, and the same balance acting through growth produces collective defect states that are kinetically trapped. Microtubules, amyloid and supramolecular fibrils, and synthetic polymers grown under crowding differ from actin mainly in their bending rigidity and elongation velocity. Because $\mathcal{G}$ increases as $L^3$, long chains should enter the defect-rich states at growth velocities far below those required for short chains, which can be tested by varying the final filament length at fixed $G/L_p$.. The scaling $\langle N_{1/2}\rangle\propto\mathcal{G}^{1/3}$ then predicts how the defect number varies with chain length and stiffness, which can be tested in experiments where the elongation rate is set by the monomer concentration.

The two-dimensional geometry studied here describes thin actin layers in which filaments lie predominantly in the plane, such as the cell cortex~\cite{salbreux2012,chugh2018} and reconstituted networks bound to lipid membranes~\cite{koster2016,sciortino2021}. In such layers filaments cannot pass over one another, and the resulting steric caging is what traps integer defects. Filament turnover, absent in our model, introduces a stress relaxation time, and defects should remain trapped only when turnover is slow compared with growth. Finally, Eq.~(\ref{eq:onethird}) assumes one defect-nucleating bend per growth-buckling length, which can be tested by measuring the bend spacing along filaments. 

The stabilization of integer defects raises a question about the fate of active torques. While continuum theories of active polar fluids predict that $+1$ spirals undergo continuous spontaneous rotation~\cite{kruse2004}, in our growing networks steric confinement kinetically traps the spiral geometry. We therefore hypothesize that when motors act on a caged spiral, the motor-driven active torque cannot dissipate via rotational flow and is instead stored as an internal shear stress within the active cage. Growth-induced self-confinement is also relevant to how living systems use topological defects as organizing centers, as in the $+1$ defects that define the body plan during {\it Hydra} regeneration~\cite{maroudas2021, ravichandran2025topology, balasubramaniam2022}. Future \textit{in vitro} experiments combining controlled actin pool depletion with adjustable myosin activity could directly test the predicted state boundaries and the dependence of the defect number on the growth number.


\section{Methods}
\subsection{Agent-based simulation of growing filaments}
The agent-based simulations were performed using the AFINES package~\cite{freedman2017} to investigate the morphology of growing F-actin networks. We systematically varied the growth rate, filament persistence length, and motor density to understand how growth, rigidity, and activity influence network morphology.

In our model, actin filaments are represented as polar worm-like chains consisting of $N+1$ beads connected by $N$ harmonic springs and $N-1$ angular harmonic springs. Volume exclusion interactions are incorporated between links of any two filaments within a cutoff distance $r_\text{ve}$. The corresponding volume exclusion energy between two links is given by
\begin{equation}
U_\text{ve} = k_\text{exv} \left( 1 - \frac{r^l_{ij}}{r_\text{ve}} \right)^2 \, ,
\label{eq:Uve}
\end{equation}
where $k_\text{exv}$ controls the strength of the volume exclusion interaction, and $r^l_{ij}$ denotes the distance of closest approach between the $i^\text{th}$ and $j^\text{th}$ links.

The potential energy of an actin filament is given by
\begin{equation}
U_F = \frac{k_a}{2} \sum_{i=1}^{N} \left( \lvert \boldsymbol{r}_i - \boldsymbol{r}_{i-1} \rvert - l_a \right)^2 
+ \frac{\kappa}{2 l_a} \sum_{i=2}^{N} \phi_i^2 \, ,
\label{eq:ufil}
\end{equation}
where $\boldsymbol{r}_i$ is the position of the $i^\text{th}$ bead, $\phi_i$ is the angle between the $i^\text{th}$ and $(i-1)^\text{th}$ links, $k_a$ is the stretching force constant, $\kappa$ is the bending modulus, and $l_a$ is the equilibrium link length. The persistence length ($L_p$) of the filament is given by $\kappa / (k_B T)$, where $k_B$ is Boltzmann’s constant and $T$ is the temperature (see Eq.~\ref{eq:update} below).

Each filament is initialized with a single link and grows from the barbed end at a rate $k^+$. When the length of the barbed-end link reaches $2l_a$, a new bead is inserted at the midpoint of the link, and growth continues at the barbed end. This growth mechanism is implemented by increasing the rest length of the harmonic spring corresponding to the barbed-end link. The controlled growth rate $G$ is the barbed-end association rate constant; $G_0=k^+=11.4\,\mu$M$^{-1}$s$^{-1}$ is the bare value. The elongation velocity is $v_g=Gc\,\delta$, where $c$ is the free G-actin concentration and $\delta$ is the contour length added per subunit. Because the monomer pool is finite, $c$ and hence $v_g$ decrease during a run; the theory uses the initial velocity $v_g(0)=Gc_0\delta$. Growth ceases once the filaments reach a steady-state length determined by the nucleator and subunit pool densities. We neglect filament shrinkage, as it is minimal during the initial growth regime considered here.

Motors were modeled as Hookean springs, each with two ends (heads 1 and 2) capable of binding to and unbinding from filaments. The potential energy of a single motor is 
\begin{equation}
    U_\text{m}=\frac{k_{m}}{2} (|\boldsymbol{r}_1-\boldsymbol{r}_{2}|-l_{m})^2 - (I_1+I_2) k_B T \ln{\left( k^\text{on}_{m}/k^\text{off}_{m} \right)}
\label{eq:uxl}     
\end{equation}
where $\boldsymbol{r}_{1(2)}$ is the position of head 1(2), $I_{1(2)}$ is $1$ if head 1(2) is bound and $0$ otherwise, and $k^\text{on}_{m} (k^\text{off}_{m})$ is the rate constant for binding (unbinding). When a motor is bound, it moves with the filament to which it is attached. The tensile force $F_{m}$ stored in the motor with a bound head at position $r_{m}$ is propagated to neighboring filament beads using the lever rule~\cite{freedman2017}.
Binding and unbinding events follow a Monte Carlo procedure designed to satisfy detailed balance.

The time evolution of the network was simulated using Brownian dynamics, where the position of an actin bead at each timestep is updated according to
\begin{eqnarray}
\boldsymbol{r}(t+\Delta t) &=& \boldsymbol{r}(t) + \boldsymbol{F}(\boldsymbol{r}(t)) \, \mu \, \Delta t \nonumber \\
&&+ \sqrt{\frac{k_B T \mu \Delta t}{2}} \left( \boldsymbol{W}(t) + \boldsymbol{W}(t-\Delta t) \right) \, ,
\label{eq:update}
\end{eqnarray}
where $\boldsymbol{F}(\boldsymbol{r}(t))$ is the force obtained from the gradient of the total potential energy (Eqs.~\ref{eq:Uve}--\ref{eq:uxl}), and $\boldsymbol{W}(t)$ is a vector of random numbers drawn from a standard normal distribution. The mobility $\mu$ is given by the Stokes relation $\mu = 1/(6\pi \nu a)$, where $a$ is the bead radius and $\nu$ is the dynamic viscosity of the surrounding medium. The corresponding viscous drag per unit length of an isolated filament is $\zeta_0=6\pi\nu a/l_a$.

We simulate a two-dimensional system of size $20~\mu\text{m} \times 20~\mu\text{m}$ at a constant temperature $T \approx 300~\text{K}$. To minimize finite-size effects, periodic boundary conditions are employed. A list of key model parameters and their values is provided in Table~\ref{tab:parameters}. For additional details, see Freedman \textit{et al.}~\cite{freedman2017}.

\begin{table}
  \caption{Default parameter values used in agent-based simulation with AFINES, unless specified otherwise.}
  \label{tab:parameters}
  \centering
  \begin{tabular}{ll}
    \hline
    Parameter & Numerical value \\
    \hline
    Filament link length ($l_a$) & $1\,\mu$m \\
    Filament elongation rate ($k^+$) & $11.4\,\mu$M$^{-1}$s$^{-1}$ \\
    Length added per subunit ($\delta$) & $1/370\,\mu$m \\
    Bending modulus ($\kappa$) / $L_p$ & $0.068$ pN\,$\mu$m$^2$ / $17\,\mu$m \\
    Filament link stiffness ($k_a$) & $1$ pN/$\mu$m \\
    Volume exclusion interaction radius ($r_\text{ve}$) & $0.25\,\mu$m \\
    Volume exclusion interaction strength ($k_\text{exv}$) & $0.25$ pN\,$\mu$m \\
    Motor binding rate (per head) & $1$ s$^{-1}$ \\
    Motor unbinding rate & $0.1$ s$^{-1}$ \\
    Motor velocity & $1\,\mu$m/s \\
    Motor length & $0.4\,\mu$m \\
    Motor stiffness & $1$ pN/$\mu$m \\
    Motor stall force & $0.5$ pN \\
    Simulation box size & $20\,\mu\text{m}\times 20\,\mu$m \\
    Timestep of integration ($\Delta t$) & $10^{-4}$ s \\
    $k_B T$ & $0.004$ pN\,$\mu$m \\
    \hline
  \end{tabular}
\end{table}

\subsection{Analysis of filament and network morphology}
To quantitatively characterize morphological changes in the network arising from filament growth, we evaluate filament bending by computing the compressive strain for each filament:
\begin{equation}
\theta(t) = 1 - \frac{R_e(t)}{L(t)} \, ,
\end{equation}
where $R_e(t)$ is the end-to-end distance and $L(t)$ is the contour length of the filament at time $t$. The temporal evolution of bending is quantified by the average compressive strain per filament, $\langle \theta(t) \rangle$. 
To compare bending across different parameters, we compute the mean compressive strain $\langle \theta \rangle$, averaged over time in the steady state (i.e., the final few time points) and over the ensemble.

\subsection{Analysis of nematic order and defect detection}
We quantify the nematic order and topological defects of the filament network by constructing a coarse-grained nematic director field on a regular $15\times15$ grid over a domain of size $L_0=20\,\mu\text{m}$, yielding a grid spacing of $\Delta x=\Delta y=1.33\,\mu\text{m}$. 

First, individual filament orientations $\vartheta_l$ with respect to the $x$-axis are determined from their orientation vector components $(\Delta x_l, \Delta y_l)$ via $\vartheta_l=\operatorname{atan2}(\Delta y_l,\Delta x_l)\ \mathrm{mod}\ \pi$, so that orientations lie in $[0,\pi)$ and head-tail equivalent filaments are identified.

To compute a smooth, continuous coarse-grained director field $\psi(\mathbf r)$ over the grid, the nematic tensor components are interpolated using exponentially decaying distance weights $w_l=\exp(-d_l/\lambda)$:
\begin{equation}
Q_{xx}(\mathbf r)=\frac{\sum_l w_l\cos 2\vartheta_l}{\sum_l w_l},\qquad
Q_{xy}(\mathbf r)=\frac{\sum_l w_l\sin 2\vartheta_l}{\sum_l w_l},
\end{equation}
\begin{equation}
\psi(\mathbf r)=\tfrac{1}{2}\operatorname{atan2}\left(Q_{xy},Q_{xx}\right),
\end{equation}
where $d_l$ is the distance between the grid center and the $l$th filament and $\lambda=0.001\,\mu$m, which makes the interpolation effectively a nearest-filament assignment.

Local nematic properties are evaluated by applying a hard spatial cutoff within each grid cell, restricting calculations to filaments located within a distance $d_l < \sqrt{\Delta x^2 + \Delta y^2}$ from the grid center. The local nematic director vector $\mathbf{n}_{ij}$ at grid point $(i,j)$ is obtained from the doubled-angle circular mean of the filament orientations within this cutoff neighborhood:
\begin{equation}
\mathbf n_{ij}=(\cos\psi_{ij},\sin\psi_{ij}),
\end{equation}
where $\psi_{ij} = \tfrac{1}{2}\operatorname{atan2}(\langle\sin2\vartheta_l\rangle, \langle\cos2\vartheta_l\rangle)$ represents the local coarse-grained director angle.

The local nematic order parameter $S_{ij}$ is then calculated using the double-angle formulation relative to the local director:
\begin{equation}
S_{ij} =
\frac{1}{N_{ij}}
\sum_{l \in \text{cutoff}}
\cos\left[2(\vartheta_l-\psi_{ij})\right],
\end{equation}
where $N_{ij}$ is the number of filaments within the local neighborhood. The global nematic order parameter $S_{\mathrm{global}}$ is subsequently obtained by averaging the local order parameter over the entire $15\times15$ grid:
\begin{equation}
S_{\mathrm{global}}
=
\frac{1}{N_xN_y}
\sum_{i,j} S_{ij}.
\end{equation}

Topological defects are identified using the winding-angle method~\cite{hobdell1997} applied directly to the interpolated director field $\psi(i,j)$. The director-angle differences around each grid plaquette are corrected for the $\pi$-periodicity of nematic order, and plaquettes with a total winding of $\pm\pi$ (within a tolerance of $0.05\,\text{rad}$) are identified as $\pm 1/2$ defects. Periodic boundary conditions are applied in both spatial directions. Integer $+1$ defects were identified as two $+1/2$ defects within one defect core confirmed by visual inspection.

\subsection{Analysis of filament polarity sorting}
To quantitatively measure the extent of polarity sorting (i.e., barbed end sorting), we adopt a metric based on the radial distribution of actin beads $g(r)$ and barbed ends $g(r_\text{barb})$~\cite{freedman2018nonequilibrium}. The radial distribution function is defined as
\begin{equation}
g(r) = \frac{P(r)A}{2\pi r \delta r}    
\end{equation}
where $P(r)$ is the probability that two actin beads are separated by a distance in the range [$r,r+\delta r$] and $A$ is the area of the simulation box.

From these radial distribution functions, we construct a metric for filament polarity sorting as:
\begin{equation}
I_{gb} = \int^{L}_0\frac{g(r_\text{barb})}{g(r)} dr \, ,
\end{equation}
which describes how much more closely packed the barbed ends are with respect to actin beads. As filament barbed ends sort into nematic defect cores, we require a metric that can be used to compare two scenarios (i.e., growth rates) with different defect densities. Thus, we construct the composite metric:
\begin{equation}
\mathcal{P} = \langle I_{gb}\rangle \langle\rho_{1/2}\rangle    
\end{equation}
where $\rho_{1/2}$ is the density of half-integer defects. The averages are done over many ensembles and time points.

\subsection{Defect tracking}
Topological defects were identified independently in each frame using the winding number of the coarse-grained nematic director field. Defect trajectories were then reconstructed by linking defects between successive frames using a nearest-neighbor assignment algorithm with charge conservation. Tracking was initialized from a manually verified reference frame to ensure reliable defect identities. Only defects present in the reference frame were assigned persistent track IDs, and no new tracks were created in subsequent frames.

For each track, candidate defects in subsequent frames are evaluated based on two primary criteria: charge conservation and spatial proximity.
Only defects with an identical topological charge ($s$) to the existing track are considered, enforcing strict charge matching.
The displacement between the previous position $(x_0, y_0)$ and a candidate defect $(x, y)$ must satisfy the maximum jump constraint:
\begin{equation}
    d = \sqrt{(x - x_0)^2 + (y - y_0)^2} < \Delta r_{\max},
\end{equation}
where the maximum allowed displacement between consecutive frames is set to $\Delta r_{\max} = 3.0\,\mu$m. The candidate minimizing this distance is selected.

To account for temporary occlusion or false negatives in individual frames, trajectories are allowed up to $N_{\mathrm{missing}} = 4$ consecutive missing detections, during which the defect position is held constant at its last known coordinates. 
Following trajectory assembly, short-lived or spurious tracks are filtered out by enforcing a minimum lifetime threshold of $N_{\mathrm{min}} = 10$ frames. Finally, to reduce localization noise and yield smooth trajectories, the remaining coordinate sequences of length greater than two are processed using a one-dimensional Gaussian smoothing filter with a standard deviation of one frame. Note that the $+1$ integer defects were detected and tracked as a pair of $+1/2$ defects. The distance between bound pairs was calculated by manually identifying such pairs and then calculating the inter-defect distance between such $+1/2$ defects from their tracked trajectories.

\section{Appendix: Derivation of growth-induced active stress}
\label{app:active_stress}

The macroscopic active stress ($\sigma_{act}$) generated by a discrete network of elements is given by the spatial density of their microscopic force dipoles. For a 2D network, this is given by:
\begin{equation}
\sigma_{act} = \rho_{num} p
\end{equation}
where $\rho_{num}$ is the number density of the filaments (filaments per unit area) and $p$ is the longitudinal force dipole moment generated by a single filament. To find the active stress generated strictly by filament polymerization, we calculate the force dipole $p$ for a single filament of length $L$ growing at a velocity $v_g$ through a sterically crowded environment.

As the filament polymerizes, its barbed end (located at $x = L$) pushes against the sterically jammed network, exerting a localized contact force $+F_{tip}$ onto the surrounding matrix. Because the system is situated in a highly viscous, overdamped environment, the filament must be in mechanical equilibrium. Therefore, this tip force must be perfectly balanced by the distributed frictional drag resisting the backward displacement of the filament body. 

Assuming the surrounding network imparts an effective friction coefficient $\zeta$ per unit length, and the filament elongates against this matrix at a relative velocity proportional to $v_g$, the distributed drag force per unit length exerted by the filament onto the network is $-\zeta v_g$. Force balance on the network requires that the sum of the forces vanishes:
\begin{equation}
F_{tip} + \int_{0}^{L} (-\zeta v_g) \, dx = 0
\end{equation}
\begin{equation}
F_{tip} = \zeta v_g L
\end{equation}

The force dipole moment $p$ of a 1D object aligned along the $x$-axis is defined as the first spatial moment of the force distribution $f(x)$ it exerts on its environment:
\begin{equation}
p = \int_{0}^{L} x f(x) \, dx
\end{equation}
The total force distribution $f(x)$ exerted by the growing filament consists of the localized tip force at $x=L$ and the uniform distributed drag along the body ($0 \leq x < L$):
\begin{equation}
f(x) = F_{tip} \delta(x - L) - \zeta v_g
\end{equation}
Substituting this force distribution into the dipole integral yields:
\begin{equation}
p = \int_{0}^{L} x \left[ F_{tip} \delta(x - L) - \zeta v_g \right] dx
\end{equation}
\begin{equation}
p = L F_{tip} - \zeta v_g \int_{0}^{L} x \, dx
\end{equation}
Substituting $F_{tip} = \zeta v_g L$ into the equation gives:
\begin{equation}
p = L (\zeta v_g L) - \zeta v_g \left( \frac{L^2}{2} \right) = \frac{1}{2} \zeta v_g L^2
\end{equation}
Because $p > 0$, the force dipole is expansile (acting to push the material outward), which characterizes the fundamental ``growth pressure'' of the system.

We upscale the single-filament dipole to the macroscopic continuum stress by multiplying it by the filament number density $\rho_{num}$:
\begin{equation}
\sigma_{act} = \rho_{num} p = \rho_{num} \left( \frac{1}{2} \zeta v_g L^2 \right)
\end{equation}
Introducing the local length density $\rho$ (total filament contour length per unit area) as $\rho = \rho_{num} L$, we obtain the expression for the macroscopic active stress:
\begin{equation}
\sigma_{act} = \frac{1}{2} \rho \zeta v_g L
\end{equation}

\section*{Supporting Information}

The following files are available free of charge.
\begin{itemize}
  \item Captions for Movies S1 to S5 (PDF)
  \item Movie S1: polarity sorting and half-integer defect nucleation in a growing network
  \item Movie S2: formation of a $+1$ spiral defect
  \item Movie S3: formation of a $+1$ target defect
  \item Movie S4: fragmentation of an incipient spiral into a bound $+1/2$ pair
  \item Movie S5: formation of a $-1/2$ defect pair
\end{itemize}

\section*{Data and code availability}
AFINES is publicly available~\cite{freedman2017}. Modified simulation codes and analysis scripts are available at \url{https://github.com/BanerjeeLab/AFINES_growth}.

\section*{Author contributions}
D.S.B.\ and X.L.\ performed simulations and analysis; S.B.\ designed the study, developed the theory and performed analysis; D.S.B. and S.B. wrote the paper.

\section*{Notes}
The authors declare no competing financial interest.

\section*{Acknowledgments}
SB acknowledges support from the National Science Foundation (NSF MCB-2203601).

\providecommand{\latin}[1]{#1}
\makeatletter
\providecommand{\doi}
  {\begingroup\let\do\@makeother\dospecials
  \catcode`\{=1 \catcode`\}=2 \doi@aux}
\providecommand{\doi@aux}[1]{\endgroup\texttt{#1}}
\makeatother
\providecommand*\mcitethebibliography{\thebibliography}
\csname @ifundefined\endcsname{endmcitethebibliography}
  {\let\endmcitethebibliography\endthebibliography}{}

\end{document}